\documentclass[a4paper,11pt]{article}
\pdfoutput=1

\usepackage{jcappub}
\renewcommand{\afterAuthorSpace}{\vskip 8pt}
\usepackage[T1]{fontenc} 
\usepackage{graphicx}
\usepackage{float}
\usepackage{placeins}
\usepackage{tablefootnote}
\usepackage{pbox}
\usepackage{booktabs}
\usepackage{makecell}
\usepackage{multirow}
\usepackage{array}
\usepackage{mleftright}
\usepackage[ISO]{diffcoeff}
\usepackage{siunitx}
\usepackage{hyperref}
\usepackage[multiple]{footmisc}
\usepackage[capitalise]{cleveref}
\usepackage{algorithm}
\usepackage{algpseudocode}

\makeatletter
\input{aas_macros.sty}
\let\jnl@style=\relax
\makeatother

\DeclareSIUnit{\pc}{pc}
\DeclareSIUnit{\kpc}{\kilo\pc}
\DeclareSIUnit{\Mpc}{\mega\pc}
\DeclareSIUnit{\Gpc}{\giga\pc}
\DeclareSIUnit{\hHubble}{\text{\ensuremath{h}}}
\crefname{section}{\S}{\S}
\crefformat{section}{\S#2#1#3}
\crefmultiformat{section}{\S#2#1#3}{ and~\S#2#1#3}{, \S#2#1#3}{ and~\S#2#1#3}
\AddToHook{cmd/appendix/before}{%
    \crefalias{chapter}{appendix}%
    \crefalias{section}{appendix}%
    \crefalias{subsection}{appendix}%
}

\title{Optimal Estimator for the Trispectrum Amplitude Given a Model in the Isotropic Basis}
\author[1]{William Ortolá Leonard}
\author[2]{and Zachary Slepian}

\affiliation[1]{Department of Physics, University of Florida,\\2001 Museum Rd., Gainesville, FL 32611, USA}
\affiliation[2]{Department of Astronomy, University of Florida,\\211 Bryant Space Science Center, Gainesville, FL 32611, USA}
\emailAdd{wortola@ufl.edu}
\emailAdd{zslepian@ufl.edu}

\abstract{In this work, we evaluate the optimal estimator for the trispectrum using the isotropic basis functions, providing a general framework that may be applied to different theoretical trispectrum models. By exploiting the separability of the radial coefficients and the spherical-harmonic representation of the isotropic basis functions, we show that the estimator may be expressed in terms of convolutions of filtered density fields. We investigate two different approaches: a cubic-linear contribution, which may be related to the $3$--$1$ kurto-spectrum, and a quadratic-quadratic contribution, which may be related to the $2$--$2$ kurto-spectrum. In both cases, we demonstrate that the optimal trispectrum estimator may be expressed as a weighted sum of integrals over filtered kurt-spectra. These results establish a connection between the optimal trispectrum estimator and kurt-spectra, providing a possible approach toward reducing the computational complexity of four-point statistics while retaining their sensitivity to cosmological information.}

\newcommand{\veck}{\mathbf{k}}
\newcommand{\vecq}{\mathbf{q}}
\newcommand{\vecp}{\mathbf{p}}
\newcommand{\vecx}{\mathbf{x}}
\newcommand{\vecr}{\mathbf{r}}
\newcommand{\vecs}{\mathbf{s}}
\newcommand{\hatr}{\widehat{\mathbf{r}}}
\newcommand{\hatk}{\widehat{\mathbf{k}}}

\newcommand{\PP}{\mathcal{P}}
\newcommand{\tj}[6]{\begin{pmatrix} {#1} & {#2} & {#3}\\ {#4} & {#5} & {#6}\end{pmatrix}}

\newcommand{\dirac}{\delta^{[3]}_{\rm D}}

\newcommand{\FanO}{\mathcal{O}}
\newcommand{\dobs}[1]{\tilde{\delta}^{\mathrm{o}}_{#1}}
\newcommand{\Ccoef}[2]{C_{\ell_{#1},n_{#2}}}
\newcommand{\intk}[1]{\int\!\frac{d^3 #1}{(2\pi)^3}}

\newcommand{\conv}{\star}
\newcommand{\EE}{\mathcal{E}}
\newcommand{\FilD}[2]{\widehat{D}_{\ell_{#1},n_{#2}}}
\newcommand{\MFil}[2]{\widehat{M}_{\ell_{#1},n_{#2}}}
\begin{document}

\maketitle

\section{Introduction}\label{sec:intro}
The 4-Point Correlation Function (4PCF) and its Fourier-space counterpart, the trispectrum, have gained increasing attention in Large-Scale Structure (LSS) cosmology due to their potential to extract information beyond that available from lower-order clustering statistics. In particular, the 4PCF and trispectrum are sensitive to non-Gaussianity generated both by primordial physics and gravitational evolution \cite{phil_4pcf,Ortola_4PCF,niu_axion_trispectrum,reinhard_axion,Reinhard_Polyspectra_Axion,Caprini_helicity_Inflation_PV_model,shiraishii,Bartolo_PV_CMB,cabass_no_go,cabass,stefanyszyn,thavanesan_no_go,Sadra_PV_inflation,ortola_cov_I,ortola_cov_II}. Furthermore, their parity-odd components (\textit{e.g.} in the isotropic basis of \cite{cahn_iso}) enable probing if the Universe respects parity symmetry, motivating recent searches using data from the Baryon Oscillation Spectroscopic Survey (BOSS) and the Dark Energy Spectroscopic Instrument (DESI) \cite{phil_parity,hou_parity,Krolewski_No_PV_det,Slepian_Parity_Meas_DESI,Hou_Parity_odd_2,GAO_QUIJOTE_Kurto_Test}, and the \textsc{Quijote-Odd} simulations \cite{villaescusa2020quijote,coulton,Ortola_Quijote_No_PV_Halos,GAO_QUIJOTE_Kurto_Test,jamieson_pops}, as well as the proposal to use lensing of the CMB by LSS \cite{CMB_Greco_PV}. 

Given the wealth of cosmological data from ongoing and recently completed surveys such as the DESI, Euclid, and SPHEREx \cite{DESI_DR1_paper,Euclid_Review,spherex}, together with the growing and future datasets from the Vera C. Rubin Observatory's Legacy Survey of Space and Time (LSST), the Nancy Grace Roman Space Telescope, and the proposed DESI-run-2 survey \cite{Ivezi_2019_LSSTReview,roman_wang_spec,roadmap} the 4PCF presents a unique opportunity to understand the Universe and its properties.

However, extracting cosmological information from the full 4PCF remains challenging due to its high computational cost and the large number of configurations that must be measured \cite{phil_4pcf,Hou_Even_4PCF,Ortola_4PCF_Meas_DESIY1,hou_covar}. Furthermore, performing statistical analyses with the 4PCF requires an accurate covariance matrix. Given the large number of degrees of freedom the covariance matrix is particularly difficult to estimate, which could lead to a very noisy inverse covariance and therefore inaccurate results. So far, the analytical covariance matrices used in 4PCF analyses have relied on the Gaussian Random Field (GRF) approximation \cite{hou_covar,hou_parity,Analytic4PC,chellino_may_grf_cov}, first developed for the 3PCF in \cite{se_3pt_alg, se_3pcf_bao, se_boss_3pcf}. More recently, some of us have extended the 4PCF covariance template beyond the GRF approximation by deriving the one-loop corrections involving second- and third-order density perturbations as well as all of the relevant galaxy bias terms \cite{ortola_cov_I,ortola_cov_II}, although these contributions have yet to be used in observational analyses. 

Motivated by these challenges, alternative approaches have been developed to extract cosmological information from 4-point statistics while reducing their computational and statistical complexity. The computational complexity is handled by separable optimal estimators \cite{regan_bispectrum_real,Fergusson_CMB_Trispectrum_Optimal_Estimator}, while the statistical complexity is dealt with the integrated trispectrum \cite{gualdi_2021_trispec,gualdi_2022_data_trispec}, parity-odd power spectra \cite{jamieson_pops}, and kurto-spectra \cite{munshi_2011_trispec_est,GAO_QUIJOTE_Kurto_Test,GAO_Kurto_TEST_DESI_BOSS}. In particular, kurto-spectra compress the trispectrum into power-spectrum-like quantities constructed by cross-correlating either a cubic and a linear density field, or two quadratic density fields, following similar approaches developed for the bispectrum \cite{schmitt_modal_bispec,schmitt_optimal_bispectrum}.

In this work, we evaluate the optimal estimator for any trispectrum that can be expressed with the isotropic basis \cite{cahn_iso,iso_gen}. Since any statistically isotropic trispectrum model can, in principle, be decomposed in this basis, our approach offers a general framework that may be applied to different theoretical models. We show that the resulting estimator may be expressed in terms of convolutions of filtered density fields, allowing us to establish a connection with the kurto-spectra and their ability to compress the information contained in the full trispectrum. 

This work is structured as follows. \Cref{sec:cubic-cubic} evaluates the trispectrum combination leading to a cubic-linear like kurto-spectra, while \Cref{sec:Quadratic-Quadratic} evaluates the term leading to a quadratic-quadratic like kurto-spectra. In \Cref{Sec:Discussion}, we give a discussion and future directions for this work. Finally, in \Cref{sec:Window_fct_Treatment} we give the mathematical treatment to include the window function to the trispectrum. In \Cref{sec:Numerical_Implementation} we demonstrate how to apply our results numerically and their computational cost, and in \Cref{sec:efficient_SH_computation} we discuss how to evaluate spherical harmonics efficiently.

\section{Cubic-Linear Contribution}
\label{sec:cubic-cubic}
\cite{regan_bispectrum_real} defines the optimal estimator for the trispectrum amplitude in their Eq. (17) as
\begin{align}\label{eq:Estimator_def}
\mathcal{E} ={}&
\int
\frac{d^3\veck_1\,d^3\veck_2\,d^3\veck_3\,d^3\veck_4}{(2\pi)^{3}(2\pi)^{3}(2\pi)^{3}(2\pi)^{3}}
\frac{
\left\langle
\tilde{\delta}_{\veck_1}\tilde{\delta}_{\veck_2}
\tilde{\delta}_{\veck_3}\tilde{\delta}_{\veck_4}
\right\rangle_{\rm c}
}{
P(k_1)P(k_2)P(k_3)P(k_4)
}\nonumber\\
&\times
\Bigg[
\tilde{\delta}_{\veck_1}^{\mathrm{obs}}
\tilde{\delta}_{\veck_2}^{\mathrm{obs}}
\tilde{\delta}_{\veck_3}^{\mathrm{obs}}
\tilde{\delta}_{\veck_4}^{\mathrm{obs}}
-6\left\langle
\tilde{\delta}_{\veck_1}^{\mathrm{sim}}
\tilde{\delta}_{\veck_2}^{\mathrm{sim}}
\right\rangle
\tilde{\delta}_{\veck_3}^{\mathrm{obs}}
\tilde{\delta}_{\veck_4}^{\mathrm{obs}}
+3\left\langle
\tilde{\delta}_{\veck_1}^{\mathrm{sim}}
\tilde{\delta}_{\veck_2}^{\mathrm{sim}}
\right\rangle
\left\langle
\tilde{\delta}_{\veck_3}^{\mathrm{sim}}
\tilde{\delta}_{\veck_4}^{\mathrm{sim}}
\right\rangle
\Bigg],
\end{align}
where $\tilde{\delta}_{\veck}\equiv \tilde{\delta}(\veck)$ is the galaxy or density perturbation. $\delta^{\rm obs}$ represents the observed density perturbations from real galaxy surveys, while $\delta^{\rm sim}$ are from simulations. $\langle\tilde{\delta}_{\veck_1}\times\cdots\times\tilde{\delta}_{\veck_4}\rangle_{\rm c}$ is the connected theory trispectrum. The last two terms within parentheses appear as a way to handle the survey geometry. 

However, as shown in \Cref{sec:Window_fct_Treatment}, we deal with the survey geometry via a window function. We may therefore eliminate the last two terms from \Cref{eq:Estimator_def} to obtain
\begin{equation}
\label{eq:Estimator_with_Window}
\mathcal{E}
=\prod_{i=1}^{4}\int_{\veck_i}
\big\langle \tilde{\delta}_{\veck_1}\tilde{\delta}_{\veck_2}
\tilde{\delta}_{\veck_3}\tilde{\delta}_{\veck_4}\big\rangle_{\rm c}\;
\frac{\dobs{\veck_1}\dobs{\veck_2}
\dobs{\veck_3}\dobs{\veck_4}}
{P(k_1)P(k_2)P(k_3)P(k_4)},
\end{equation}
where we are using $\int_{\veck}\equiv\int d^3\veck/(2\pi)^3$, and $\dobs{\veck}\equiv\delta^{\mathrm{obs}}_{\veck}$ for brevity. Then, we introduce the definition of the trispectrum $T(\veck_1,\veck_2,\veck_3,\veck_4)$
\begin{equation}
\big\langle\tilde{\delta}_{\veck_1}\tilde{\delta}_{\veck_2}
\tilde{\delta}_{\veck_3}\tilde{\delta}_{\veck_4}\big\rangle_{\rm c}
=(2\pi)^3\,\dirac(\veck_{1234})\,
T(\veck_1,\veck_2,\veck_3,\veck_4),
\end{equation}
where we have defined $\veck_{1234}\equiv\veck_1+\veck_2+\veck_3+\veck_4$. Using \Cref{eq:splitted_Windowed_Trispectra}, the trispectrum may then be decomposed in the isotropic basis functions, $\PP_{\ell_1,\ell_2,\ell_3}$ \cite{cahn_iso,iso_gen} (defined in \Cref{eq:iso_def}), to obtain
\begin{align}\label{eq:estimator_with_Dirac}
\mathcal{E}
&= (2\pi)^3\sum_{n_1,n_2,n_3=1}^{N_{\rm con.}}\sum_{\ell_1,\ell_2,\ell_3}\prod_{i=1}^{4}\int_{\veck_i}
\dirac(\veck_{1234})\;
F_{n_1,n_2,n_3}^{\ell_1\ell_2\ell_3}C_{\ell_1,n_1}(k_1)C_{\ell_2,n_2}(k_2)C_{\ell_3,n_3}(k_3)\nonumber\\\;
&\qquad\qquad\qquad\qquad\quad\times\PP_{\ell_1\ell_2\ell_3}(\hatk_1,\hatk_2,\hatk_3)\;
\frac{\dobs{\veck_1}\dobs{\veck_2}
\dobs{\veck_3}\dobs{\veck_4}}{P(k_1)P(k_2)P(k_3)P(k_4)}.
\end{align}
In \Cref{eq:estimator_with_Dirac} we only evaluate for the $T^{W}(\veck_1,\veck_2,\veck_3)$ permutation. However we demonstrate how to evaluate the other contributions in \Cref{sec:Permutation_treatement}. Integrating over $\veck_4$ with the Dirac delta, \Cref{eq:estimator_with_Dirac} becomes
\begin{align}
\mathcal{E}=&\,4\sum_{n_1,n_2,n_3}\,\sum_{\ell_1,\ell_2,\ell_3}
\intk{\veck_1}\intk{\veck_2}\intk{\veck_3}\,
F_{n_1,n_2,n_3}^{\ell_1\ell_2\ell_3}C_{\ell_1,n_1}(k_1)C_{\ell_2,n_2}(k_2)C_{\ell_3,n_3}(k_3)
\nonumber\\
&\qquad\qquad\qquad\qquad\times\PP_{\ell_1\ell_2\ell_3}(\hatk_1,\hatk_2,\hatk_3)\,
\frac{\dobs{\veck_1}\,\dobs{\veck_2}\,\dobs{\veck_3}\,\dobs{-\veck_1-\veck_2-\veck_3}}{P(k_1)P(k_2)P(k_3)P(|\veck_1+\veck_2+\veck_3|)}.
\label{eq:k4-integrated}
\end{align}
The isotropic basis functions may be written in terms of the spherical harmonics \cite{cahn_iso,iso_gen}
\begin{align}\label{eq:iso_def}
  \PP_{\ell_1\ell_2\ell_3}(\hatk_1,\hatk_2,\hatk_3) = (-1)^{\sum_{i=1}^3\ell_i}\sum_{m_i=-\ell_i}^{\ell_i}
\tj{\ell_1}{\ell_2}{\ell_3}{m_1}{m_2}{m_3} Y_{\ell_1m_1}(\hatk_1)
Y_{\ell_2m_2}(\hatk_2)Y_{\ell_3m_3}(\hatk_3),
\end{align}
and since the trispectrum remains separable in the $\veck_i$, as demonstrated in \Cref{sec:Window_fct_Treatment}, the optimal estimator may be rewritten as
\begin{align}
\EE=&\,4\sum_{n_1,n_2,n_3}\,\sum_{\ell_1,\ell_2,\ell_3}\sum_{m_1,m_2,m_3}(-1)^{\ell_1+\ell_2+\ell_3}
\tj{\ell_1}{\ell_2}{\ell_3}{m_1}{m_2}{m_3}F_{n_1,n_2,n_3}^{\ell_1\ell_2\ell_3}
\nonumber\\
&\quad\times\int_{\veck_1}\int_{\veck_2}\int_{\veck_3}\,C_{\ell_1,n_1}(k_1)C_{\ell_2,n_2}(k_2)C_{\ell_3,n_3}(k_3)
\nonumber\\
&\quad\times Y_{\ell_1m_1}(\hatk_1)
Y_{\ell_2m_2}(\hatk_2)Y_{\ell_3m_3}(\hatk_3)\,
\frac{\dobs{\veck_1}\dobs{\veck_2}\dobs{\veck_3}\,\dobs{-\veck_1-\veck_2-\veck_3}}{P(k_1)P(k_2)P(k_3)P(|\veck_1+\veck_2+\veck_3|)}.
\label{eq:harmonic}
\end{align}
Then, we define the filtered field
\begin{align}\label{eq:def_filter_field}
&\widehat{D}_{\FanO,i}^{\ell_1,\ell_2,\ell_3}(\veck_i)
\equiv \Ccoef{i}{i}(k_i)\,Y_{\ell_i m_i}(\hatk_i)\,\frac{\dobs{\veck_i}}{P(k_i)},
\end{align}
which enables expressing the estimator in products of convolutions as
\begin{align}\label{eq:Cubic-like-convolution}
\EE
&=\,4\sum_{\rm ALL}\Gamma^{\ell_1,\ell_2,\ell_3}_{m_1,m_2,m_3,n_1,n_2,n_3}\intk{\veck_1}\intk{\veck_2}\,
\FilD{1}{1}(\veck_1)\FilD{2}{2}(\veck_2)
\left[\frac{\dobs{}}{P}\conv\FilD{3}{3}\right](-\veck_1-\veck_2)
\nonumber\\
&=\,4\sum_{\rm ALL}\Gamma^{\ell_1,\ell_2,\ell_3}_{m_1,m_2,m_3,n_1,n_2,n_3}\intk{\veck_1}\,
\FilD{1}{1}(\veck_1)
\left[\left(\frac{\dobs{}}{P}\conv\FilD{3}{3}\right)
\conv\FilD{2}{2}\right](-\veck_1),
\end{align}
where we have defined the weight
\begin{align}
\Gamma^{\ell_1,\ell_2,\ell_3}_{m_1,m_2,m_3,n_1,n_2,n_3}\equiv(-1)^{\ell_1+\ell_2+\ell_3}
\tj{\ell_1}{\ell_2}{\ell_3}{m_1}{m_2}{m_3}F_{n_1,n_2,n_3}^{\ell_1,\ell_2,\ell_3},
\end{align}
and have written all of the sums as a single sum dennoted by subscript ``ALL''. 

The convolution structure displayed by \Cref{eq:Cubic-like-convolution} may be related to the kurto-spectrum, which is constructed by cross-correlating a cubic density field with a linear density field. We recall that the cubic density field may be written as the Fourier transform (FT) of the configuration-space density field to give
\begin{equation}
\tilde{\delta}_3(\veck)
= \mathcal{F}\left[\delta^3(\vecx)\right]=
\int_{\vecq}\int_{\vecp} 
\tilde{\delta}_{\vecp}\,
\tilde{\delta}_{\vecq-\vecp}\,
\tilde{\delta}_{\veck-\vecq},
\label{eq:delta_cubed}
\end{equation}
where the number 3 subscript on the density field indicates this is a result from the product of a density field to the cube in configuration space, and $\mathcal{F}$ denotes the Fourier transform operator. Equivalently, this expression may be written as two successive convolutions,
\begin{equation}
\tilde{\delta}_3(\veck)
=
\big[(\tilde{\delta}\conv\tilde{\delta})\conv\tilde{\delta}\big](\veck).
\label{eq:delta_cubed_conv}
\end{equation}

Comparing the above Equation with \Cref{eq:Cubic-like-convolution}, we observe that the two expressions have the same convolution structure. However, in our case, each density field is multiplied by a different filter. To make this connection explicit, we define
\begin{equation}\label{eq:def_D4_filter_den_field}
\widehat{D}_4(\veck)
\equiv
\frac{\dobs{\veck}}{P(k)},
\end{equation}
and introduce the filtered cubic density field
\begin{equation}
\widehat{\mathcal{D}}^{(3)}_{\rm ALL}(\veck)
\equiv
\left[
\left(
\widehat{D}_4\conv\FilD{3}{3}
\right)
\conv\FilD{2}{2}
\right](\veck).
\label{eq:filtered_cubic}
\end{equation}
Expanding the convolutions explicitly, we obtain
\begin{align}
\widehat{\mathcal{D}}^{(3)}_{\rm ALL}(\veck)
={}&
\int_{\vecq}\int_{\vecp}
\widehat{D}_4(\vecp)
\FilD{3}{3}(\vecq-\vecp)
\FilD{2}{2}(\veck-\vecq)
\nonumber\\
={}&
\int_{\vecq}\int_{\vecp}
\frac{\dobs{\vecp}}{P(p)}
\FilD{3}{3}(\vecq-\vecp)
\FilD{2}{2}(\veck-\vecq).
\label{eq:filtered_cubic_expanded}
\end{align}

Comparing \Cref{eq:delta_cubed} with \Cref{eq:filtered_cubic_expanded}, we find that $\widehat{\mathcal{D}}^{(3)}_{\rm ALL}(\veck)$ has the same structure as $\delta^3(\veck)$, but with different weights applied to each density field. In particular, the wave-vectors may be identified as
\begin{equation}
\begin{aligned}
&\vecp = -\left(\veck_1+\veck_2+\veck_3\right),\\
&\vecq-\vecp = \veck_3,\\
&\veck-\vecq = \veck_2,
\end{aligned}
\end{equation}
where $\veck=-\veck_1$. Using the definition in \Cref{eq:filtered_cubic},
we may rewrite \Cref{eq:Cubic-like-convolution} as
\begin{equation}
\EE
=\,4
\sum_{\rm ALL}
\Gamma^{\ell_1,\ell_2,\ell_3}_{m_1,m_2,m_3,n_1,n_2,n_3}
\int_{\veck_1}
\FilD{1}{1}(\veck_1)\;
\widehat{\mathcal{D}}^{(3)}_{\rm ALL}(-\veck_1).
\label{eq:estimator_cubic_linear}
\end{equation}
This expression has the structure of a cross-spectrum between a filtered cubic density field and a filtered linear density field, analogous to a $3$--$1$ kurto-spectrum. We therefore define the filtered kurto-spectrum as
\begin{equation}
\widehat{P}^{(3,1)}_{\rm ALL}(k)
\equiv
\int\frac{d\Omega_{\hatk}}{4\pi}
\FilD{1}{1}(\veck)
\widehat{\mathcal{D}}^{(3)}_{\rm ALL}(-\veck).
\label{eq:filtered_kurt_spectrum}
\end{equation}
Substituting this definition into \Cref{eq:estimator_cubic_linear}, and using
\begin{equation}
\int_{\veck}
=
\int\frac{k^2\,dk}{2\pi^2}
\int\frac{d\Omega_{\hatk}}{4\pi},
\end{equation}
we obtain
\begin{equation}
\boxed{
\EE
=\,4
\sum_{\rm ALL}
\Gamma^{\ell_1,\ell_2,\ell_3}_{m_1,m_2,m_3,n_1,n_2,n_3}
\int\frac{k^2\,dk}{2\pi^2}
\widehat{P}^{(3,1)}_{\rm ALL}(k).}
\label{eq:estimator_kurt_spectrum}
\end{equation}

Thus, we have expressed our original trispectrum estimator as a weighted sum of integrals over filtered $3$--$1$ kurto-spectra. The difference from the standard kurto-spectrum is that our filtered density fields contain the radial coefficients and spherical harmonics arising from the isotropic basis decomposition of the trispectrum.

\section{Quadratic-Quadratic Contribution}\label{sec:Quadratic-Quadratic}
Expressing the Dirac delta with an intermediate variable $\vecs$ integration via the identity \cite{phil_4pcf}
\begin{equation}\label{eq:dirac_grouping}
\dirac(\veck_1+\veck_2+\veck_3+\veck_4)
=\int d^3\vecs\;
\dirac(\veck_1+\veck_2+\vecs)\;
\dirac(\veck_3+\veck_4-\vecs)\footnotemark,
\end{equation}
\footnotetext{We can choose this pairing of the wave-vectos within the two Dirace delta function in \Cref{eq:dirac_grouping} without loss of generality. Since the final trispectrum amplitude has no argument dependence one can compute the different pairings and reach the same conclusion.}we may rewrite \Cref{eq:Estimator_with_Window} as
\begin{align}
\EE
=&\,4\,(2\pi)^3\prod_{i=1}^4\int_{\veck_i}
\int d^3\vecs\;
\dirac(\veck_1+\veck_2+\vecs)\;
\dirac(\veck_3+\veck_4-\vecs)\sum_{n_1,n_2,n_3}\sum_{\ell_1,\ell_2,\ell_3}
F_{n_1,n_2,n_3}^{\ell_1\ell_2\ell_3}
\nonumber\\
&\quad\times
C_{\ell_1,n_1}(k_1)C_{\ell_2,n_2}(k_2)C_{\ell_3,n_3}(k_3)\;
\frac{\dobs{\veck_1}\dobs{\veck_2}
\dobs{\veck_3}\dobs{\veck_4}}{P(k_1)P(k_2)P(k_3)P(k_4)}\PP_{\ell_1\ell_2\ell_3}(\hatk_1,\hatk_2,\hatk_3),
\label{eq:split-start}
\end{align}
after using \Cref{eq:splitted_Windowed_Trispectra} in the same manner as in \Cref{sec:cubic-cubic}. Now, we also expand the isotropic basis functions in terms of the spherical harmonics, and then integrate over $\veck_1$ and $\veck_3$ to obtain
\begin{align}\label{eq:quadratic-quadtaric_start}
\EE
=& \,(2\pi)^{-3} \sum_{\rm ALL}\Gamma^{\ell_1,\ell_2,\ell_3}_{m_1,m_2,m_3,n_1,n_2,n_3}
\int_{\veck_2}\int_{\veck_4}\int d^3\vecs\;
\Ccoef{1}{1}(|-\veck_2-\vecs|)\;
\Ccoef{2}{2}(k_2)\;
\nonumber\\
&\qquad\quad\times \;
\Ccoef{3}{3}(|-\veck_4+\vecs|)Y_{\ell_1m_1}\left(\widehat{-\veck_2-\vecs}\right)
Y_{\ell_2m_2}(\hatk_2)\,
Y_{\ell_3m_3}\left(\widehat{-\veck_4+\vecs}\right)
\nonumber\\
&\qquad\quad\times
\frac{\delta^{\mathrm{o}}_{-\veck_2-\vecs}
\dobs{\veck_2}
\delta^{\mathrm{o}}_{-\veck_4+\vecs}\dobs{\veck_4}}{P(|-\veck_2-\vecs|)P(k_2)P(|-\veck_4+\vecs|)P(k_4)}.
\end{align}
Once again we have expressed all the sums into a single sum with subscript ``ALL''. Analogously to \Cref{eq:def_filter_field}, we may define a modified filtered field
\begin{equation}\label{eq:def_Modified_filter_field}
\widehat{M}_{\ell_i,n_i}(\veck_i;\vecs)
\equiv \Ccoef{i}{i}
\left(|-\veck_i\mp\vecs|\right)
Y_{\ell_i m_i}\!\left(\widehat{-\veck_i\mp\vecs}\right)
\frac{\tilde{\delta}^{\mathrm{o}}_{-\veck_i\mp\vecs}}{P(|-\veck_i\mp\vecs|)},
\end{equation}
where we choose the plus or minus sign depending on which $N=\{2,4\}$ we have. Then, \Cref{eq:quadratic-quadtaric_start} may be rewritten in terms of convolutions as 
\begin{equation}\label{eq:Convoluted_quad_quad}
\EE=\,4\,(2\pi)^{-3}\sum_{\rm ALL}\Gamma^{\ell_1,\ell_2,\ell_3}_{m_1,m_2,m_3,n_1,n_2,n_3}
\int d^3\vecs\,
\big[\MFil{1}{1}\conv \FilD{2}{2}\big](-\vecs)
\left[\MFil{3}{3}\conv\frac{\delta^{\mathrm{o}}}{P}\right](\vecs).
\end{equation}

Similarly to \Cref{sec:cubic-cubic}, the convolution structure obtained above may be related to the kurto-spectrum, which in this case is constructed by cross-correlating two quadratic density fields. We recall that the quadratic density field may obtained from the inverse FT of the configuration-space squared density field as
\begin{equation}
\tilde{\delta}^2(\vecs)
=
\int_{\vecp}
\tilde{\delta}_{\vecp}\tilde{\delta}_{\vecs-\vecp}.
\label{eq:delta_squared}
\end{equation}
Equivalently, this expression may be written as a convolution,
\begin{equation}
\tilde{\delta}^2(\vecs)
=
[\tilde{\delta}\conv\tilde{\delta}](\vecs).
\label{eq:delta_squared_conv}
\end{equation}
Comparing the expression in \Cref{eq:delta_squared_conv} to the quadratic-quadratic contribution obtained in \Cref{eq:Convoluted_quad_quad}, we observe that both have the same convolution structure. However, in our case, each density field is multiplied by a different filter function. Hence, we define two filtered quadratic density fields,
\begin{align}
\widehat M^{(2)}_{12,\rm ALL}(-\vecs)
&\equiv
\int_{\veck_2}
\MFil{1}{1} (\veck_2,\vecs)
\FilD{2}{2}(\veck_2),
\\
\widehat M^{(2)}_{34,\rm ALL}(\vecs)
&\equiv
\int_{\veck_4}
\MFil{3}{3}
(\veck_4;\vecs) 
\frac{\dobs{\veck_4}}{P(k_4)}.
\label{eq:filtered_quadratic_fields}
\end{align}
Comparing these expressions to \Cref{eq:Convoluted_quad_quad}, we find that both filtered fields have the same structure as $\delta^2(\vecs)$, but with different weights applied to each density field. Using these definitions, we may rewrite the quadratic--quadratic kurto-spectrum as
\begin{align}
\EE
=&\,4\,
\sum_{\rm ALL}
\Gamma^{\ell_1,\ell_2,\ell_3}_{m_1,m_2,m_3,n_1,n_2,n_3}
\int \frac{d^3\vecs}{(2\pi)^3}\;
\widehat M^{(2)}_{12,\rm ALL}(-\vecs)\;
\widehat M^{(2)}_{34,\rm ALL}(\vecs).
\label{eq:estimator_quadratic_quadratic}
\end{align}
This expression has the structure of a cross-spectrum between two filtered quadratic density fields, analogous to a $2$--$2$ kurto-spectrum. We therefore define the filtered kurto-spectrum as
\begin{align}
\widehat P^{(2,2)}_{\rm ALL}(s)
\equiv&
\int\frac{d\Omega_{\hat{s}}}{4\pi}\; \widehat M^{(2)}_{12,\rm ALL}(-\vecs)\; \widehat M^{(2)}_{34,\rm ALL}(\vecs).
\label{eq:filtered_kurt_spectrum_22}
\end{align}
Substituting this definition into \Cref{eq:estimator_quadratic_quadratic}, we obtain
\begin{equation}
\boxed{
\EE = 4\sum_{\rm ALL}
\Gamma^{\ell_1,\ell_2,\ell_3}_{m_1,m_2,m_3,n_1,n_2,n_3}
\int \frac{s^2\,ds}{2\pi^2}\,
\widehat P^{(2,2)}_{\rm ALL}(s)
}.
\label{eq:estimator_kurt_spectrum_22}
\end{equation}
Thus, we have expressed our original trispectrum estimator as a weighted sum of integrals over filtered $2$-$2$ kurto-spectra. The difference from the standard kurto-spectrum is that our filtered density fields contain the radial coefficients and spherical harmonics arising from the isotropic basis decomposition of the trispectrum model.

\section{Concluding Discussion} \label{Sec:Discussion}
In this work, we have constructed an optimal estimator for any trispectrum that exploits the isotropic basis functions, providing a general framework that may be applied to different theoretical trispectrum models. We have shown that, by exploiting the separability of the radial coefficients, as well as, the spherical-harmonic representation of the isotropic basis functions, the estimator may be expressed in terms of convolutions of filtered density fields. Furthermore, we have demonstrated that these convolutions have the same mathematical structure as the kurto-spectra. The trispectrum estimator thus can be expressed as a weighted sum of integrals over filtered kurto-spectra.

In particular, we have investigated two different ways of expressing our estimator. First, by integrating over the left-over wave-vector, $\veck_4$, we obtained a cubic-linear contribution, which may be related to the $3$-$1$ kurt-spectrum constructed by cross-correlating a cubic density field with a linear density field. Second, by introducing an intermediate wave-vector, $\vecs$, and separating the Dirac delta into two functions, we obtained a quadratic-quadratic contribution, which may be related to the $2$-$2$ kurt-spectrum constructed by cross-correlating two quadratic density fields. These results establish a connection between the trispectrum optimal estimator (given a model) and the kurto-spectra, suggesting a possible approach to reducing the computational complexity associated with full 4PCF analyses.

Future work will focus on implementing these estimators and evaluating their performance compared to direct measurements of the full 4PCF. In particular, we aim to investigate how much cosmological information may be retained by the filtered kurt-spectra and whether they can give a computationally efficient alternative to the full trispectrum. This will require numerical validation using cosmological simulations, together with an investigation of their covariance matrices and the effects of realistic survey geomtry. We are particularly interested in applying these methods to parity-even and parity-odd trispectrum models, with the goal of extracting cosmological information and searching for signatures of new physics in current and future galaxy surveys, such as DESI, DESI-run-2 Euclid, SPHEREx, and Roman.

\section*{Acknowledgments}

WOL acknowledges support from the National Science Foundation Graduate Research Fellowship under Grant No.\ DGE-2236414. Any opinions, findings, and conclusions or recommendations expressed in this material are those of the author(s) and do not necessarily reflect the views of the National Science Foundation. ZS acknowledges funding from NASA grant number 80NSSC24M0021. ZS and WOL acknowledge useful conversations with members of the Slepian Group at the University of Florida, and during the online conference Parity Violation from Home.

\appendix
\section{Window Function Treatment}\label{sec:Window_fct_Treatment}
The windowed galaxy 4PCF may be written as
\begin{align}
\zeta^{\rm W}(\vecr_1,\vecr_2,\vecr_3)
=&
\int\frac{d^3\vecx}{V}\,
\delta(\vecx)\delta(\vecx+\vecr_1)
\delta(\vecx+\vecr_2)\delta(\vecx+\vecr_3)
\nonumber\\
&\times
W(\vecx)W(\vecx+\vecr_1)
W(\vecx+\vecr_2)W(\vecx+\vecr_3),
\label{eq:Window_4PCF}
\end{align}
where $W(\vecx)$ represents the survey window function and $V$ is the survey volume. We may rewrite the density fields in terms of their inverse FTs via
\begin{equation}
\delta(\vecx)
=
\int_{\veck}
e^{-i\veck\cdot\vecx}\,\tilde{\delta}_{\veck},
\end{equation}
to obtain
\begin{align}\label{eq:Window_4PCF_FT}
\zeta^{\rm W}(\vecr_1,\vecr_2,\vecr_3)
&=
\int\frac{d^3\vecx}{V}\,
W(\vecx)W(\vecx+\vecr_1)
W(\vecx+\vecr_2)W(\vecx+\vecr_3)\nonumber\\
&\times \int_{\vecq} \int_{\vecq_1}\int_{\vecq_2}\int_{\vecq_3}\;e^{-i\sum_{j=1}^3\vecq_j\cdot\vecr_j}\;\, e^{-i(\vecq+\vecq_1+\vecq_2+\vecq_3)\cdot\vecx}\; \tilde{\delta}_{\vecq}\tilde{\delta}_{\vecq_1}\tilde{\delta}_{\vecq_2}\tilde{\delta}_{\vecq_3}.
\end{align}
We now take the connected expectation value over realizations of the density field and retain only the connected piece. Using the definition of the trispectrum, we have
\begin{align}\label{eq:Window_Trispectrum_def}
&\left\langle \tilde{\delta}_{\vecq} \tilde{\delta}_{\vecq_1}\tilde{\delta}_{\vecq_2}\tilde{\delta}_{\vecq_3}
\right\rangle_{\rm c}=
(2\pi)^3 \dirac(\vecq+\vecq_1+\vecq_2+\vecq_3) \left[T(\vecq_1,\vecq_2,\vecq_3)+\;3\;{\rm cyc.,}\right]
\end{align}
where the subscript c denotes the connected trispectrum and the angle brackets the expectation value over realizations. Although the presence of a non-trivial window function breaks translation invariance in the observed field, the expectation value of the underlying density perturbations remains translation invariant. Furthermore, the window function is deterministic and therefore does not need to be included inside the expectation value. 

Substituting \Cref{eq:Window_Trispectrum_def} into \Cref{eq:Window_4PCF_FT} for the first cyclic permutation we obtain
\begin{align}
\zeta^{\rm W}(\vecr_1,\vecr_2,\vecr_3)
&=(2\pi)^3 \int\frac{d^3\vecx}{V}\,
W(\vecx)W(\vecx+\vecr_1)
W(\vecx+\vecr_2)W(\vecx+\vecr_3)\nonumber\\
&\times \int_{\vecq} \;\prod_{i=1}^{3} \left[\int_{\vecq_i}\;e^{-i\vecq_i\cdot\vecr_i}\right]\;\, e^{-i(\vecq+\vecq_1+\vecq_2+\vecq_3)\cdot\vecx}\;
\nonumber\\
&\times
\dirac(\vecq+\vecq_1+\vecq_2+\vecq_3)\;
T(\vecq_1,\vecq_2,\vecq_3).
\end{align}
Integrating over $\vecq$ with the Dirac delta removes the dependence on $\vecx$ from the plane waves since we obtain $\vecq=-(\sum_{i=1}^3\vecq_i)$. We thus obtain
\begin{align}
\zeta^{\rm W}(\vecr_1,\vecr_2,\vecr_3)
&= \int\frac{d^3\vecx}{V} \,W(\vecx)W(\vecx+\vecr_1) W(\vecx+\vecr_2)W(\vecx+\vecr_3)
\nonumber\\
&\times \int_{\vecq_1}\int_{\vecq_2}\int_{\vecq_3} e^{-i\sum_{j=1}^3\vecq_j\cdot\vecr_j} \,T(\vecq_1,\vecq_2,\vecq_3).
\label{eq:Window_Intermediate}
\end{align}
This is an important intermediate result, since the dependence on the survey window function is now separated from the Fourier-space trispectrum. 

To obtain the windowed trispectrum, we now take the FT of \Cref{eq:Window_Intermediate} with respect to the three separation vectors $\vecr_i$, such that
\begin{align}\label{eq:int_wv_zeta}
T^{\rm W}
(\veck_1,\veck_2,\veck_3)
&= \prod_{j=1}^{3} \left[\int d^3\vecr_j\, e^{i\veck_j\cdot\vecr_j} \right]\int\frac{d^3\vecx}{V} \,W(\vecx)W(\vecx+\vecr_1)W(\vecx+\vecr_2)W(\vecx+\vecr_3)\nonumber\\
&\times  \int_{\vecq_1}\int_{\vecq_2}\int_{\vecq_3}
e^{-i\sum_{j=1}^3\vecq_j\cdot\vecr_j}\;T(\vecq_1,\vecq_2,\vecq_3).
\end{align}
We may simplify \Cref{eq:int_wv_zeta} by introducing an analog to the ``4PCF'' but for the window function,
\begin{align}
\mathcal{W}(\vecr_1,\vecr_2,\vecr_3)
\equiv&
\int\frac{d^3\vecx}{V}\,
W(\vecx)W(\vecx+\vecr_1) W(\vecx+\vecr_2)W(\vecx+\vecr_3).
\label{eq:Window_4PCF_def}
\end{align}
We may also exploit the isotropic basis decomposition and separability of the trispectrum model to perform the integrations over the $\vecq_i$. In particular, the inverse FT of the theory trispectrum (\textit{i.e.,} the last line of \Cref{eq:int_wv_zeta}) may be expressed as
\begin{align}
\prod_{i=1}^{3}\left[\int_{\vecq_i} e^{-i\vecq_i\cdot\vecr_i} \right]\;T(\vecq_1,\vecq_2,\vecq_3)=
\sum_{\mathcal{O}}
\sum_{\ell_1,\ell_2,\ell_3}
C_{\mathcal{O}}^{\ell_1\ell_2\ell_3}
(r_1,r_2,r_3)
\PP_{\ell_1\ell_2\ell_3}
(\hatr_1,\hatr_2,\hatr_3),
\label{eq:Window_Theory_RealSpace}
\end{align}
where $C_{\mathcal{O}}^{\ell_1\ell_2\ell_3}$ represents the bias coefficients and contains the radial dependence obtained from the inverse FT of the theory model. 

Now substituting \Cref{eq:Window_4PCF_def,eq:Window_Theory_RealSpace} into \Cref{eq:int_wv_zeta}, we obtain
\begin{align}
T^{\rm W}
(\veck_1,\veck_2,\veck_3)
&=
\prod_{i=1}^{3}\left[
\int d^3\vecr_i\, e^{i\veck_i\cdot\vecr_i}\right] \;\mathcal{W}(\vecr_1,\vecr_2,\vecr_3)
\nonumber\\
&\times \sum_{\mathcal{O}}
\sum_{\ell_1,\ell_2,\ell_3}
C_{\mathcal{O}}^{\ell_1\ell_2\ell_3}
(r_1,r_2,r_3) \PP_{\ell_1\ell_2\ell_3} (\hatr_1,\hatr_2,\hatr_3).
\label{eq:Window_Theory_Product}
\end{align}
We now expand the window 4PCF, \Cref{eq:Window_4PCF_def}, in the isotropic basis, writing
\begin{align}
\mathcal{W}(\vecr_1,\vecr_2,\vecr_3)
&=
\sum_{L_1,L_2,L_3}
\mathcal{W}_{L_1L_2L_3}(r_1,r_2,r_3)\PP_{L_1L_2L_3} (\hatr_1,\hatr_2,\hatr_3).
\label{eq:Window_Isotropic_Expansion}
\end{align}
Replacing the window 4PCF with this expansion in \Cref{eq:Window_Theory_Product}, we find
\begin{align}\label{eq:Trisp_after_window_in_iso}
T^{\rm W}
(\veck_1,\veck_2,\veck_3)
&=
\int d^3\vecr_1\,\int d^3\vecr_2\,\int d^3\vecr_3\,
e^{i\sum_{j=1}^{3}\veck_j\cdot\vecr_j}
\sum_{L_1,L_2,L_3}
\mathcal{W}_{L_1L_2L_3}(r_1,r_2,r_3)
\nonumber\\
&\times
\sum_{\mathcal{O}}
\sum_{\ell_1,\ell_2,\ell_3}
C_{\mathcal{O}}^{\ell_1\ell_2\ell_3}
(r_1,r_2,r_3)
\PP_{L_1L_2L_3}
(\hatr_1,\hatr_2,\hatr_3)
\PP_{\ell_1\ell_2\ell_3}
(\hatr_1,\hatr_2,\hatr_3).
\end{align}
The product of two isotropic basis functions may be expressed as a sum over a single isotropic basis function via
\begin{align}
&\PP_{L_1L_2L_3}
(\hatr_1,\hatr_2,\hatr_3)\,
\PP_{\ell_1\ell_2\ell_3}
(\hatr_1,\hatr_2,\hatr_3)\nonumber\\
&\qquad=
\sum_{\lambda_1,\lambda_2,\lambda_3}
\mathcal{G}^{
\lambda_1\lambda_2\lambda_3
}_{\ell_1\ell_2\ell_3,L_1L_2L_3}\,\PP_{\lambda_1\lambda_2\lambda_3} (\hatr_1,\hatr_2,\hatr_3),
\label{eq:Window_Basis_Product}
\end{align}
where $\mathcal{G}$ is the modified Gaunt coefficient \cite{cahn_iso,ortola_cov_I,ortola_cov_II,Ortola_4PCF}. Substituting this result into \Cref{eq:Trisp_after_window_in_iso} we obtain
\begin{align}\label{eq:Before_PWE_T_window}
T^{\rm W}
(\veck_1,\veck_2,\veck_3)
&=\sum_{L_1,L_2,L_3}
\sum_{\mathcal{O}}
\sum_{\ell_1,\ell_2,\ell_3}
\sum_{\lambda_1,\lambda_2,\lambda_3}
\int d^3\vecr_1\,\int d^3\vecr_2\,\int d^3\vecr_3\,
e^{i\sum_{j=1}^{3}\veck_j\cdot\vecr_j}
\nonumber\\
&\times
\mathcal{W}_{L_1L_2L_3} (r_1,r_2,r_3)\; C_{\mathcal{O}}^{\ell_1\ell_2\ell_3}(r_1,r_2,r_3)
\nonumber\\
&\times \mathcal{G}^{\lambda_1\lambda_2\lambda_3 }_{\ell_1\ell_2\ell_3,L_1L_2L_3}
\PP_{\lambda_1\lambda_2\lambda_3} (\hatr_1,\hatr_2,\hatr_3).
\end{align}

Next, we express the exponent in the Legendre polynomials basis using the plane-wave expansion as
\begin{equation}
e^{i\veck\cdot\vecr}
=
\sum_{\lambda=0}^{\infty}
(2\lambda+1)i^\lambda j_\lambda(kr)
\mathcal L_\lambda(\hatk\cdot\hatr),
\end{equation}
which using Eqs. (3.4) and (F.1) in \cite{Ortola_4PCF}, we can re-express in terms of the isotropic basis functions as
\begin{align}
&e^{i\sum_{j=1}^{3}\veck_j\cdot\vecr_j}=
(4\pi)^3 i^{\lambda_1+\lambda_2+\lambda_3}\PP_{\lambda_1\lambda_2\lambda_3}
(\hatk_1,\hatk_2,\hatk_3)
\prod_{i=1}^{3}j_{\lambda_i}(k_i r_i).
\end{align}
We therefore can integrate \Cref{eq:Before_PWE_T_window} over $\hatk_i$ to obtain 
\begin{align}
T^{\rm W}
(\veck_1,\veck_2,\veck_3)
&=(4\pi)^3
\sum_{L_1,L_2,L_3}
\sum_{\mathcal O}
\sum_{\ell_1,\ell_2,\ell_3}
\sum_{\lambda_1,\lambda_2,\lambda_3}
i^{\lambda_1+\lambda_2+\lambda_3}
\nonumber\\
&\quad\times
\prod_{i=1}^{3}
\left[\int r_i^2\,dr_i\,
j_{\lambda_i}(k_i r_i)\right]
\nonumber\\
&\quad\times
\mathcal W_{L_1L_2L_3}(r_1,r_2,r_3)
C_{\mathcal O}^{\ell_1\ell_2\ell_3}
(r_1,r_2,r_3)
\nonumber\\
&\quad\times
\mathcal G^{\lambda_1\lambda_2\lambda_3}_{
\ell_1\ell_2\ell_3,L_1L_2L_3}
\PP_{\lambda_1\lambda_2\lambda_3}
(\hatk_1,\hatk_2,\hatk_3).
\label{eq:Window_Final}
\end{align}

Finally, we may discretize the integrals as in \cite{Smith_Zaldarriaga_Algo_Bisp} and obtain 
\begin{align}\label{eq:splitted_Windowed_Trispectra}
T^{\rm W}
(\veck_1,\veck_2,\veck_3)&= (4\pi)^3\sum_{n_1,n_2,n_3=1}^{N_{\rm con.}}\sum_{\lambda_1,\lambda_2,\lambda_3}F^{\lambda_1\,\lambda_2\,\lambda_3}_{n_1\,n_2\,n_3}\,C_{\lambda_1,n_1}(k_1)\,C_{\lambda_2,n_2}(k_2)\nonumber \\
&\qquad\qquad\qquad\qquad\times C_{\lambda_3,n_3}(k_3)\,\PP_{\lambda_1\lambda_2\lambda_3}(\hatk_1,\hatk_2,\hatk_3)
\end{align}
where we have expressed each integral as a sum over $n_i$, and $N_{\rm con.}$ indicates the minimum number of $r_i$ bins needed to approximate the integral. We have also defined
\begin{align}
&F^{\lambda_1\,\lambda_2\,\lambda_3}_{n_1\,n_2\,n_3} \equiv i^{\lambda_1+\lambda_2+\lambda_3}\sum_{L_1,L_2,L_3}
\sum_{\mathcal{O}}
\sum_{\ell_1,\ell_2,\ell_3} \mathcal{G}^{\lambda_1\lambda_2\lambda_3}_{\ell_1\ell_2\ell_3,L_1L_2L_3}  \\
&\qquad\qquad\times\;\mathcal{W}_{L_1L_2L_3} (r_{1,n_1},r_{2,n_2},r_{3,n_3})\,C_{\mathcal{O}}^{\ell_1\ell_2\ell_3} (r_{1,n_1},r_{2,n_2},r_{3,n_3}),\nonumber\\
\nonumber\\
&C_{\lambda_i,n_i} (k_i)\equiv \Delta r_{i,n_i}\,r_{i,n_i}^2 \,j_{\lambda_i}(k_i \,r_{i,n_i}),
\end{align}
to show how the dependence on $r_i$ is now captured in terms of dummy indices. \Cref{eq:splitted_Windowed_Trispectra} shows that the windowed trispectrum may be written as a sum over isotropic basis functions, with the window function modifying the radial coefficients through the modified Gaunt, $\mathcal{G}$. Consequently, the expression remains formally separable in the wave-vectors $\veck_i$.

\section{Treatment of the Permutations}\label{sec:Permutation_treatement}
Here, we show that the permutations entering the trispectrum can be easily incorporated by altering the weights in our results in the main text. 

We examine the way that permutations of the theory model enter at two stages. First, in \Cref{sec:Window_fct_Treatment} to incorporate the window function, and second, in \Cref{sec:cubic-cubic,sec:Quadratic-Quadratic} to obtain the optimal estimator. 

\subsection{Permutations of the Trispectrum in \Cref{sec:Window_fct_Treatment}}
\label{sec:Perms_Interm_T}
In \Cref{eq:Window_Trispectrum_def}, the connected trispectrum is written as the sum of four terms, corresponding to the four choices of the wave-vector that is \textit{not} one of the three wave-vectors chosen (typically $\bf{k}_1, \bf{k}_2, \bf{k}_3$) to specify the trispectrum. The derivation leading to \Cref{eq:Window_Intermediate} keeps only $T(\vecq_1,\vecq_2,\vecq_3)$.\footnote{We here use $\bf{q}_i$, not ${\bf k}_i$, as the former are dummy variables integrated over in \Cref{sec:Window_fct_Treatment}.} We now evaluate the other three terms.

For the first term, let
\begin{equation}
\zeta_{0}(\vecr_1,\vecr_2,\vecr_3)
\equiv\int_{\vecq_1}\int_{\vecq_2}\int_{\vecq_3}
 e^{-i(\vecq_1\cdot\vecr_1+\vecq_2\cdot\vecr_2+\vecq_3\cdot\vecr_3)}\,
 T(\vecq_1,\vecq_2,\vecq_3).
\label{eq:perm_zeta0}
\end{equation}
This is the theory contribution appearing in \Cref{eq:Window_Intermediate}, before multiplication by the window's 4PCF.

Consider the permutation $T(\vecq,\vecq_2,\vecq_3)$, where $\vecq$ is the wave-vector associated with $\delta(\vecx)$ in \Cref{eq:Window_4PCF_FT}. Integrating over $\vecq_1$ with the Dirac delta sets
\begin{equation}\label{eq:qs_equality}
\vecq_1=-(\vecq+\vecq_2+\vecq_3).
\end{equation}
The phase in \Cref{eq:Window_4PCF_FT} therefore becomes
\begin{align}
&e^{-i\vecq_1\cdot\vecr_1-i\vecq_2\cdot\vecr_2-i\vecq_3\cdot\vecr_3}
=e^{i\vecq\cdot\vecr_1}
 e^{-i\vecq_2\cdot(\vecr_2-\vecr_1)}
 e^{-i\vecq_3\cdot(\vecr_3-\vecr_1)},
\label{eq:perm_first_phase}
\end{align}
while the other complex exponentials in \Cref{eq:Window_4PCF_FT} that have a dependence on $\vecx$ become unity after imposing \Cref{eq:qs_equality}, as in the derivation of \Cref{eq:Window_Intermediate}. Consequently,
\begin{align}
\zeta_{1}(\vecr_1,\vecr_2,\vecr_3)
&=\int_{\vecq}\int_{\vecq_2}\int_{\vecq_3}
 e^{i\vecq\cdot\vecr_1}
 e^{-i\vecq_2\cdot(\vecr_2-\vecr_1)}
 e^{-i\vecq_3\cdot(\vecr_3-\vecr_1)}\,
 T(\vecq,\vecq_2,\vecq_3)
\nonumber\\
&=\zeta_{0}(-\vecr_1,\vecr_2-\vecr_1,\vecr_3-\vecr_1).
\label{eq:perm_zeta1}
\end{align}
Repeating the same integration for $T(\vecq_1,\vecq,\vecq_3)$ and $T(\vecq_1,\vecq_2,\vecq)$ yields
\begin{align}
\zeta_{2}(\vecr_1,\vecr_2,\vecr_3)
&=\zeta_{0}(\vecr_1-\vecr_2,-\vecr_2,\vecr_3-\vecr_2),
\nonumber\\
\zeta_{3}(\vecr_1,\vecr_2,\vecr_3)
&=\zeta_{0}(\vecr_1-\vecr_3,\vecr_2-\vecr_3,-\vecr_3).
\label{eq:perm_zeta23}
\end{align}
These changes of arguments are the same changes of the ``primary point'' discussed in Appendix B.2 of \cite{Ortola_4PCF}. 

We may write the general relation out as follows. For brevity, we denote the triples of arguments on the right-hand sides of \Cref{eq:perm_zeta0,eq:perm_zeta1,eq:perm_zeta23} by $\vecr^{[a]}=(\vecr^{[a]}_1,\vecr^{[a]}_2,\vecr^{[a]}_3)$, with $a=0,1,2,3$ and $\vecr^{[0]}_i=\vecr_i$. These correspond to the different choices of the primary point among the four galaxies, with $a=0$ representing the original primary point. Explicitly, we have
\begin{align}
\vecr^{[0]} &= (\vecr_1,\vecr_2,\vecr_3),\nonumber\\
\vecr^{[1]} &= (-\vecr_1,\vecr_2-\vecr_1,\vecr_3-\vecr_1),\nonumber\\
\vecr^{[2]} &= (\vecr_1-\vecr_2,-\vecr_2,\vecr_3-\vecr_2),\nonumber\\
\vecr^{[3]} &= (\vecr_1-\vecr_3,\vecr_2-\vecr_3,-\vecr_3).
\end{align}
Thus,
\begin{equation}
\zeta(\vecr_1,\vecr_2,\vecr_3)
=\sum_{a=0}^{3}\zeta_0(\vecr^{[a]}_1,\vecr^{[a]}_2,\vecr^{[a]}_3).
\label{eq:perm_zeta_total}
\end{equation}

\paragraph{Decoupling the Angular Part:} When we expand \Cref{eq:perm_zeta_total} the isotropic basis will alter the coefficients given the more complicated argument structure. For instance, using \Cref{eq:Window_Theory_RealSpace}, the contribution in \Cref{eq:perm_zeta1} has the form
\begin{align}
\zeta_{1}(\vecr_1,\vecr_2,\vecr_3)
={}&\sum_{\mathcal O}\sum_{\ell_1,\ell_2,\ell_3}
 C_{\mathcal O}^{\ell_1\ell_2\ell_3}
 (r_1,|\vecr_2-\vecr_1|,|\vecr_3-\vecr_1|)
\nonumber\\
&\quad\times
 \PP_{\ell_1\ell_2\ell_3}
 \left(-\hatr_1,\widehat{\vecr_2-\vecr_1},\widehat{\vecr_3-\vecr_1}\right).
\label{eq:perm_shifted_theory}
\end{align}

We first consider the angular dependence in \Cref{eq:perm_shifted_theory},
\begin{equation}
\PP_{\ell_1\ell_2\ell_3}
\left(
-\hatr_1,
\widehat{\vecr_2-\vecr_1},
\widehat{\vecr_3-\vecr_1}
\right).
\end{equation}
To express this in terms of the original separation vectors, we define $R_i\equiv|\vecr_i-\vecr_1|$, for $i=2,3$. Using the addition theorem for solid harmonics, we may write
\begin{align}
Y_{\ell m}(\widehat{\vecr_i-\vecr_1})
={}&
\frac{1}{R_i^\ell}
\sum_{a=0}^{\ell}
(-1)^a\, r_1^a\, r_i^{b}
\mathcal N_{\ell, a}
\nonumber\\
&\times
\sum_{m_a,m_b}
\langle a \,m_a,b\,(m-m_a)|\ell m\rangle
Y_{a \,m_a}(\hatr_1)Y_{b \,(m-m_a)}(\hatr_i),
\label{eq:perm_shifted_SH}
\end{align}
where $b=\ell-a$, $\langle a\,m_a,b\,m_b|\ell m\rangle$ denotes a
Clebsch--Gordan coefficient, and
\begin{equation}
\mathcal N_{\ell, a,b}
=
\sqrt{
\frac{4\pi(2\ell+1)(2\ell)!}
{(2a+1)(2b+1)(2a)!(2b)!}
}.
\label{eq:perm_translation_norm}
\end{equation}

For example, for $\ell=1$, this reduces to
\begin{equation}
Y_{1m}(\widehat{\vecr_i-\vecr_1})
=
\frac{
r_iY_{1m}(\hatr_i)-r_1Y_{1m}(\hatr_1)
}{R_i}.
\end{equation}

Substituting \Cref{eq:perm_shifted_SH} into the definition of the isotropic basis functions,
\Cref{eq:iso_def}, and using
$Y_{\ell_1m_1}(-\hatr_1)
=(-1)^{\ell_1}Y_{\ell_1m_1}(\hatr_1)$,
we obtain
\begin{align}
&\PP_{\ell_1\ell_2\ell_3}
\left(-\hatr_1,\widehat{\vecr_2-\vecr_1},
\widehat{\vecr_3-\vecr_1}\right)
\nonumber\\
&=
\sum_{a=0}^{\ell_2}
\sum_{c=0}^{\ell_3}
\frac{r_1^{a+c}r_2^b r_3^d}
{R_2^{\ell_2}R_3^{\ell_3}}
\sum_J\,
\mathcal K^{Jbd}_{\ell_1\ell_2\ell_3;ac}\,
\PP_{Jbd}(\hatr_1,\hatr_2,\hatr_3),
\label{eq:perm_shifted_PP}
\end{align}
where $b=\ell_2-a$ and $d=\ell_3-c$. The coefficient $\mathcal K$ arises from coupling the
spherical harmonics evaluated at $\hatr_1$.
To evaluate it, we use
\begin{equation}
Y_{\ell m}(\hatr)Y_{am_a}(\hatr)
=
\sum_{L,M}G^{\ell,a,L}_{m,m_a,-M}
Y_{LM}(\hatr),
\label{eq:perm_SH_coupling}
\end{equation}
where $G$ is the Gaunt integral, defined as
\begin{align}
G^{\ell,a,L}_{m,m_a,M}
={}&(-1)^M
\sqrt{
\frac{(2\ell+1)(2a+1)(2L+1)}{4\pi}}
\begin{pmatrix}
\ell&a&L\\
0&0&0
\end{pmatrix}
\begin{pmatrix}
\ell&a&L\\
m&m_a&M
\end{pmatrix}.
\label{eq:perm_Q_coupling}
\end{align}
Applying this identity twice gives
\begin{align}
&Y_{\ell_1m_1}(\hatr_1)
Y_{a m_a}(\hatr_1)
Y_{c\,m_c}(\hatr_1)
\nonumber\\
&\quad=
\sum_{L,M}\sum_{J,M_J}
G^{\ell_1,a,L}_{m_1,\mu,-M}
G^{L,c,J}_{M,m_c,-M_J}
Y_{JM_J}(\hatr_1);
\label{eq:perm_three_SH_coupling}
\end{align}
the coefficient in \Cref{eq:perm_shifted_PP} is 
\begin{align}
&\mathcal K^{Jbd}_{\ell_1\ell_2\ell_3;ac}
=
(-1)^J
\mathcal N_{\ell_2a}\mathcal N_{\ell_3c}
\sum_{m_1,m_2,m_3,m_a,m_c}\sum_{L,M}\sum_{M_J}
\begin{pmatrix}
\ell_1&\ell_2&\ell_3\\
m_1&m_2&m_3
\end{pmatrix}
\nonumber\\
&\quad\times
\langle a\,m_a,b\,(m_2-m_a)|\ell_2m_2\rangle
\langle c\,m_c,d\,(m_3-m_c)|\ell_3m_3\rangle
\nonumber\\
&\quad\times
G^{\ell_1,a,L}_{m_1,m_a,-M}
G^{L,c,J}_{M,m_c,-M_J}
\begin{pmatrix}
J&b&d\\
M_J&\,(m_2-m_a)&\,(m_3-m_c)
\end{pmatrix}.
\label{eq:perm_K_coefficient}
\end{align}
\paragraph{Decoupling the Radial Part:} We now consider the radial coefficient in \Cref{eq:perm_shifted_theory}. Following the expansion in powers of the separation vectors, we write
\begin{align}
C_{\mathcal O}^{\ell_1\ell_2\ell_3}
(r_1,|\vecr_2-\vecr_1|,|\vecr_3-\vecr_1|)
={}&
\sum_{n_1,n_2,n_3}
c_{\mathcal O;n_1n_2n_3}^{\ell_1\ell_2\ell_3}\,
r_1^{n_1}
|\vecr_2-\vecr_1|^{n_2}
|\vecr_3-\vecr_1|^{n_3},
\label{eq:perm_radial_powers}
\end{align}
where the coefficients
$c_{\mathcal O;n_1n_2n_3}^{\ell_1\ell_2\ell_3}$
specify the radial expansion.

The powers of the separation vectors may be expanded
in Legendre polynomials, $\mathcal L_j$, as
\begin{equation}
|\vecr_i-\vecr_1|^n
=
\sum_{j=0}^{\infty}
C_j^{(n)}(r_1,r_i)
\mathcal L_j(\hatr_1\cdot\hatr_i),
\qquad i=2,3,
\label{eq:perm_radial_Legendre}
\end{equation}
where
\begin{equation}
C_j^{(n)}(r_1,r_i)
=
\frac{2j+1}{2}
\int_{-1}^{1}d\mu_i\,
(r_1^2+r_i^2-2r_1r_i\mu_i)^{n/2}\;
\mathcal L_j(\mu_i),
\label{eq:perm_Cj_definition}
\end{equation}
for $\mu_i=\hatr_1\cdot\hatr_i$.

Substituting \Cref{eq:perm_radial_Legendre} into
\Cref{eq:perm_radial_powers}, we obtain
\begin{align}
&C_{\mathcal O}^{\ell_1\ell_2\ell_3}
(r_1,|\vecr_2-\vecr_1|,|\vecr_3-\vecr_1|)
\nonumber\\
&=
\sum_{n_1,n_2,n_3}
c_{\mathcal O;n_1n_2n_3}^{\ell_1\ell_2\ell_3}
r_1^{n_1}
\sum_{j_2,j_3}
C_{j_2}^{(n_2)}(r_1,r_2)
C_{j_3}^{(n_3)}(r_1,r_3)
\nonumber\\
&\qquad\times
\mathcal L_{j_2}(\hatr_1\cdot\hatr_2)
\mathcal L_{j_3}(\hatr_1\cdot\hatr_3).
\label{eq:perm_C_Legendre_expansion}
\end{align}
Using the spherical harmonic addition theorem,
\begin{equation}
\mathcal L_j(\hatr_1\cdot\hatr_i)
=
\frac{4\pi}{2j+1}
\sum_{m=-j}^{j}
Y_{jm}(\hatr_1)Y_{jm}^{*}(\hatr_i),
\label{eq:perm_Legendre_SH}
\end{equation}
the product of the two Legendre polynomials becomes
\begin{align}
&\mathcal L_{j_2}(\hatr_1\cdot\hatr_2)
\mathcal L_{j_3}(\hatr_1\cdot\hatr_3)
\nonumber\\
&=
\frac{(4\pi)^2}{(2j_2+1)(2j_3+1)}
\sum_{m_2,m_3}
Y_{j_2m_2}(\hatr_1)
Y_{j_3m_3}(\hatr_1)
\nonumber\\
&\qquad\times
Y_{j_2m_2}^{*}(\hatr_2)
Y_{j_3m_3}^{*}(\hatr_3).
\label{eq:perm_two_Legendre_SH}
\end{align}
We may combine the two spherical harmonics evaluated
at $\hatr_1$ using
\begin{align}
Y_{j_2m_2}(\hatr_1)Y_{j_3m_3}(\hatr_1)
={}&
\sum_{J,M}(-1)^M
\sqrt{
\frac{(2j_2+1)(2j_3+1)(2J+1)}{4\pi}
}
\nonumber\\
&\times
\begin{pmatrix}
j_2&j_3&J\\
0&0&0
\end{pmatrix}
\begin{pmatrix}
j_2&j_3&J\\
m_2&m_3&-M
\end{pmatrix}
Y_{JM}(\hatr_1).
\label{eq:perm_SH_product}
\end{align}
Substituting this result into
\Cref{eq:perm_two_Legendre_SH} and using the
definition of the isotropic basis functions in
\Cref{eq:iso_def}, we find
\begin{align}
&\mathcal L_{j_2}(\hatr_1\cdot\hatr_2)
\mathcal L_{j_3}(\hatr_1\cdot\hatr_3)
=
\sum_J
\mathcal A_{Jj_2j_3}
\PP_{Jj_2j_3}
(\hatr_1,\hatr_2,\hatr_3),
\label{eq:perm_two_Legendre_iso}
\end{align}
where
\begin{equation}
\mathcal A_{Jj_2j_3}
=
(4\pi)^{3/2}
\sqrt{
\frac{2J+1}{(2j_2+1)(2j_3+1)}
}
\begin{pmatrix}
j_2&j_3&J\\
0&0&0
\end{pmatrix}.
\label{eq:perm_A_coefficient}
\end{equation}
Consequently, the radial coefficient in
\Cref{eq:perm_shifted_theory} becomes
\begin{align}
&C_{\mathcal O}^{\ell_1\ell_2\ell_3}
(r_1,|\vecr_2-\vecr_1|,|\vecr_3-\vecr_1|)
\nonumber\\
&=
\sum_{n_1,n_2,n_3}
c_{\mathcal O;n_1n_2n_3}^{\ell_1\ell_2\ell_3}
r_1^{n_1}
\sum_{j_2,j_3,J}
C_{j_2}^{(n_2)}(r_1,r_2)
C_{j_3}^{(n_3)}(r_1,r_3)
\nonumber\\
&\qquad\times
\mathcal A_{Jj_2j_3}
\PP_{Jj_2j_3}
(\hatr_1,\hatr_2,\hatr_3).
\label{eq:perm_C_final}
\end{align}

We may now combine the radial and angular results.
However, we must also account for the factors
$R_2^{-\ell_2}$ and $R_3^{-\ell_3}$ appearing in
\Cref{eq:perm_shifted_PP}. Therefore, for each term
in \Cref{eq:perm_radial_powers}, we have
\begin{align}
&r_1^{n_1}R_2^{n_2}R_3^{n_3}
\PP_{\ell_1\ell_2\ell_3}
(-\hatr_1,\widehat{\vecr_2-\vecr_1},
\widehat{\vecr_3-\vecr_1})
\nonumber\\
&=
\sum_{a,c,J}
r_1^{n_1+a+c}r_2^b r_3^d
\mathcal K^{Jbd}_{\ell_1\ell_2\ell_3;ac}
\nonumber\\
&\quad\times
R_2^{n_2-\ell_2}R_3^{n_3-\ell_3}
\PP_{Jbd}(\hatr_1,\hatr_2,\hatr_3).
\label{eq:perm_radial_angular_combined}
\end{align}
Using \Cref{eq:perm_radial_Legendre,eq:perm_two_Legendre_iso},
the remaining powers become
\begin{align}
&R_2^{n_2-\ell_2}R_3^{n_3-\ell_3}
\nonumber\\
&=
\sum_{j_2,j_3,H}
C_{j_2}^{(n_2-\ell_2)}(r_1,r_2)
C_{j_3}^{(n_3-\ell_3)}(r_1,r_3)
\nonumber\\
&\qquad\times
\mathcal A_{Hj_2j_3}
\PP_{Hj_2j_3}(\hatr_1,\hatr_2,\hatr_3).
\label{eq:perm_shifted_radial_iso}
\end{align}
The resulting angular dependence contains a product
of two isotropic basis functions, which using \Cref{eq:Window_Basis_Product} \cite{Ortola_4PCF,cahn_iso}, this product
can be reduced to
\begin{align}
&\PP_{Hj_2j_3}(\hatr_1,\hatr_2,\hatr_3)\PP_{Jbd}(\hatr_1,\hatr_2,\hatr_3)
=
\sum_{\lambda_1,\lambda_2,\lambda_3}
\mathcal G^{\lambda_1\lambda_2\lambda_3}_{
Hj_2j_3,Jbd}\,
\PP_{\lambda_1\lambda_2\lambda_3}(\hatr_1,\hatr_2,\hatr_3).
\label{eq:perm_coupled_PP}
\end{align}
Thus, the radial and angular factors in \Cref{eq:perm_shifted_theory} can be expressed in terms of a single isotropic basis function
evaluated at the original separation vectors.

\paragraph{Connecting All the Pieces:} We can now connect this result with the coefficients
introduced in \Cref{sec:Window_fct_Treatment}. In particular, we may write the contribution from \Cref{eq:perm_zeta1} as
\begin{equation}
\zeta_1(\vecr_1,\vecr_2,\vecr_3)
=
\sum_{\mathcal O}
\sum_{\gamma_1,\gamma_2,\gamma_3}
C_{\mathcal O,[1]}^{\gamma_1\gamma_2\gamma_3}
(r_1,r_2,r_3)
\PP_{\gamma_1\gamma_2\gamma_3}
(\hatr_1,\hatr_2,\hatr_3),
\label{eq:perm_new_C_expansion}
\end{equation}
where the new radial coefficients are obtained by combining \Cref{eq:perm_radial_angular_combined,eq:perm_shifted_radial_iso,eq:perm_coupled_PP}.
Explicitly,
\begin{align}
&C_{\mathcal O,[1]}^{\gamma_1\gamma_2\gamma_3}
(r_1,r_2,r_3)
=
\sum_{\ell_1,\ell_2,\ell_3}
\sum_{n_1,n_2,n_3}
c_{\mathcal O;n_1n_2n_3}^{\ell_1\ell_2\ell_3}
\nonumber\\
&\quad\times
\sum_{a=0}^{\ell_2}
\sum_{c=0}^{\ell_3}
\sum_J
r_1^{n_1+a+c}r_2^b r_3^d
\mathcal K^{Jbd}_{\ell_1\ell_2\ell_3;ac}
\nonumber\\
&\quad\times
\sum_{j_2,j_3,H}
C_{j_2}^{(n_2-\ell_2)}(r_1,r_2)
C_{j_3}^{(n_3-\ell_3)}(r_1,r_3)
\mathcal A_{Hj_2j_3}
\nonumber\\
&\quad\times
\mathcal G^{\gamma_1\gamma_2\gamma_3}_{
Hj_2j_3,Jbd}.
\label{eq:perm_new_C}
\end{align}
The same procedure may be applied to the other permutations in \Cref{eq:perm_zeta23}, giving $C_{\mathcal O,[2]}^{\gamma_1\gamma_2\gamma_3}$ and $C_{\mathcal O, [3]}^{\gamma_1\gamma_2\gamma_3}$. For the original contribution, we have
\begin{equation}
C_{\mathcal O,[0]}^{\gamma_1\gamma_2\gamma_3}
=
C_{\mathcal O}^{\gamma_1\gamma_2\gamma_3}.
\end{equation}
Using this result in the window-function treatment, the coefficient $F$ defined in \Cref{eq:splitted_Windowed_Trispectra} becomes
\begin{align}
&F_{n_1\,n_2\,n_3;,[j]}^{\lambda_1\,\lambda_2\,\lambda_3}
=i^{\lambda_1+\lambda_2+\lambda_3}
\sum_{L_1,L_2,L_3}
\sum_{\mathcal O}
\sum_{\gamma_1,\gamma_2,\gamma_3}
\nonumber\\
&\quad\times
\mathcal G^{\lambda_1\lambda_2\lambda_3}_{
\gamma_1\gamma_2\gamma_3,L_1L_2L_3}
\mathcal W_{L_1L_2L_3}
(r_{1,n_1},r_{2,n_2},r_{3,n_3})
\nonumber\\
&\quad\times
C_{\mathcal O,[j]}^{
\gamma_1\gamma_2\gamma_3}
(r_{1,n_1},r_{2,n_2},r_{3,n_3}),
\label{eq:perm_F_total}
\end{align}
where $j=\{0,1,2,3\}$ indicates the exact permutation we are evaluating.
The radial functions $C_{\lambda_i,n_i}(k_i)$ in \Cref{eq:splitted_Windowed_Trispectra} remain unchanged, since they are defined by the discretized sBf integrals. Thus, the permutations modify the coefficients $F$, while the formally separable structure of the windowed trispectrum remains the same.

\subsection{Permutations of the Trispectrum in \Cref{sec:cubic-cubic,sec:Quadratic-Quadratic}}

In \Cref{sec:cubic-cubic,sec:Quadratic-Quadratic}, we have
used the windowed trispectrum $T^{\rm W}(\veck_1,\veck_2,\veck_3)$. However, we must also account for the contributions involving $T^{\rm W}(\veck_4,\veck_2,\veck_3)$, $T^{\rm W}(\veck_1,\veck_4,\veck_3)$, and $T^{\rm W}(\veck_1,\veck_2,\veck_4)$. We focus on the contribution involving $T^{\rm W}(\veck_4,\veck_2,\veck_3)$, but the rest of them may be dealt with using the same approach. We follow a similar procedure to \Cref{sec:Perms_Interm_T} where we may express the 4PCF associated with $T^{\rm W}(\veck_4,\veck_2,\veck_3)$ as
\begin{align}\label{eq:Def_zeta_1_W_for_Perm_T}
\zeta^{\rm W}_{[1]}(\vecr_1,\vecr_2,\vecr_3)
={}&
W(-\vecr_1,\vecr_2-\vecr_1,
\vecr_3-\vecr_1)
\zeta_{0}(-\vecr_1,\vecr_2-\vecr_1,
\vecr_3-\vecr_1).
\end{align}
The window function is defined in \Cref{sec:Window_fct_Treatment} as
\begin{align}\label{eq:W_for_T_perm}
&W(-\vecr_1,\vecr_2-\vecr_1,\vecr_3-\vecr_1)= \int\frac{d^3\vecx}{V}
W(\vecx)W(\vecx-\vecr_1)
W(\vecx+\vecr_2-\vecr_1)
W(\vecx+\vecr_3-\vecr_1),
\end{align}
so changing the integration variable to
$\mathbf{y}=\vecx-\vecr_1$ in \Cref{eq:W_for_T_perm}, we obtain
\begin{align}
&W(-\vecr_1,\vecr_2-\vecr_1,\vecr_3-\vecr_1)
\nonumber\\
&=
\int\frac{d^3\mathbf{y}}{V}
W(\mathbf{y}+\vecr_1)W(\mathbf{y})
W(\mathbf{y}+\vecr_2)W(\mathbf{y}+\vecr_3)
\nonumber\\
&=
W(\vecr_1,\vecr_2,\vecr_3).
\label{eq:perm_window_identity}
\end{align}
Therefore, we only need to understand how $\zeta_0$ changes with the arguments $(-\vecr_1,\vecr_2-\vecr_1,\vecr_3-\vecr_1)$. We have solved this problem in \Cref{sec:Perms_Interm_T} and have obtained the modified weights in \Cref{eq:perm_F_total}.

\section{Numerical Implementation and Computational Cost at Runtime}
\label{sec:Numerical_Implementation}
In \Cref{sec:cubic-cubic,sec:Quadratic-Quadratic}, we have shown that the optimal trispectrum estimator may be expressed in terms of convolutions of filtered density fields. We may therefore exploit the convolution theorem to evaluate these expressions using FFTs. First, we define the inverse FT of each filtered density field as
\begin{equation}
\FilD{i}{i}(\vecx)
\equiv
\mathcal{F}^{-1}
\left[\FilD{i}{i}(\veck)\right](\vecx),
\end{equation}
where we use \Cref{eq:def_filter_field} for $i=\{1,2,3\}$, and \Cref{eq:def_D4_filter_den_field} for $i=4$; we may do analogously for \Cref{eq:def_Modified_filter_field}. For example, using the convolution theorem, the cubic--linear estimator may be expressed as
\begin{equation}
\EE
=
\sum_{\rm ALL}
F^{\ell_1,\ell_2,\ell_3}_{m_1,m_2,m_3,n_1,n_2,n_3}
\int d^3\vecx\, 
\prod_{i=1}^{4} \FilD{i}{i}(\vecx).
\label{eq:Estimator_FFT}
\end{equation}
This expression shows that the nested convolutions may be replaced by products of filtered density fields in configuration space. Thus, rather than computing each convolution independently, we may construct configuration-space filtered fields using inverse FFTs and evaluate their products directly as shown in \Cref{eq:Estimator_FFT}.

To evaluate \Cref{eq:Estimator_FFT} numerically, we start with a galaxy catalog containing $N_{\rm g}$ galaxies with positions $\vecx_j$. We first assign these galaxies to a 3D grid, for instance using TSC interpolation \cite{Hockney1988}, obtaining the density perturbation $\delta(\vecx)$, and then compute its FT, $\tilde{\delta}(\veck)$, using an FFT. Once $\tilde{\delta}(\veck)$ is obtained, the radial coefficients and spherical harmonics are evaluated at each Fourier-grid wave-vector. These are then multiplied by $\tilde{\delta}(\veck)$ to obtain the filtered density fields $\widehat D_N(\veck)$. Their inverse FT give $D_i(\vecx)$, which can subsequently be combined to evaluate the estimator. 

We note that the filtered fields are computed only once for each distinct combination of angular momenta and spherical harmonics, and may be reused when evaluating different terms in the estimator. Also the weights presented in the main text and in \Cref{sec:Window_fct_Treatment} can be computed once and reused for different calculations or models. Our proposed numerical implementation is summarized in \Cref{alg:Trispectrum_FFT}.

\begin{algorithm}[t]
\begin{algorithmic}

\Require Galaxy positions $\{\vecx_j\}_{j=1}^{N_{\rm g}}$,
weights, and $P(k)$
\State Assign galaxies to a 3D grid, \textit{e.g.} using TSC interpolation, to obtain $\delta(\vecx)$

\State Compute
$\tilde{\delta}(\veck)\gets\mathrm{FFT}[\delta(\vecx)]$

\State Compute
$D_4(\vecx)\gets
\mathrm{FFT}^{-1}[\delta(\veck)/P(k)]$

\For{each distinct filter $\alpha=\{\ell_i,n_i\}$}

    \State Evaluate the radial coefficient
    $C_{\alpha}(k)$

    \State Evaluate the spherical harmonic
    $Y_{\ell_i m_i}(\hatk)$

    \State Construct the filtered field
    $\;\widehat D_{\alpha}(\veck)\gets C_{\alpha}(k)Y_{\ell_i m_i}(\hatk_i) \delta(\veck_i)/P(k_i)$

    \State Compute $D^{\alpha}(\vecx)\gets \mathrm{FFT}^{-1}[\widehat D^{\alpha}(\veck)]$

\EndFor

\State Initialize $\EE\gets 0$

\For{each nonzero term $t$ in $\sum_{\rm ALL}$}

    \State Identify the three filtered fields
    $D_{t,1}^{\alpha}$, $D_{t,2}^{\alpha}$, and $D_{t,3}^{\alpha}$

    \State Accumulate $\EE\gets\EE + \Lambda_t^{\alpha}  \sum_{\vecx}D^{\alpha}_{t,1}(\vecx) D^{\alpha}_{t,2}(\vecx) D_{t,3}^{\alpha}(\vecx) D_4(\vecx)$

\EndFor

\State \Return $\EE$
\end{algorithmic}
\caption{Example of the proposed FFT-based evaluation of the trispectrum optimal estimator for the cubic-linear estimator of \Cref{sec:cubic-cubic}.}
\label{alg:Trispectrum_FFT}
\end{algorithm}

We may now estimate the computational cost of the numerical implementation. Let $N_{\rm grid}$ be the total number of grid cells (\textit{i.e.} if we create 256 grid cells along each dimension $N_{\rm grid}=256^3$), $N_{\rm filt.}$ the number of distinct filtered density fields, and $N_{\rm t}$ the number of nonzero terms in the sum over ALL. The initial FFT of the density field requires $\mathcal{O}(N_{\rm grid}\log N_{\rm G})$ operations. The evaluation of the radial coefficients and spherical harmonics for each filtered field requires $\mathcal{O}(N_{\rm grid})$ operations, while the inverse FFT requires $\mathcal{O}(N_{\rm grid}\log N_{\rm grid})$ operations. Consequently, constructing all the distinct filtered fields requires
\begin{equation}
\mathcal{O}\left(N_{\rm filt.}N_{\rm grid}\log N_{\rm grid}\right).
\end{equation}
Once the filtered fields have been computed, each term in \Cref{eq:Estimator_FFT} requires multiplying four fields and summing over all grid cells, resulting in a computational cost of $\mathcal{O}(N_{\rm grid})$ per term. Therefore, combining all the terms requires
\begin{equation}
\mathcal{O}\left(N_{\rm t}N_{\rm grid}\right),
\end{equation}
where $N_{\rm t}$ is the number of terms.

The total computational complexity of our estimator is thus
\begin{equation}
\boxed{
\mathcal{O}\left(
N_{\rm f}N_{\rm G}\log N_{\rm G}
+
N_{\rm t}N_{\rm G}
\right).
}
\label{eq:Computational_Cost}
\end{equation}
This expression shows that the computational cost depends not only on the number of grid cells, but also on the number of independent filtered fields and the number of terms required by the isotropic basis decomposition. In particular, increasing the maximum angular multipole or the number of radial coefficients can significantly increase the computational cost, even when the FFT grid remains fixed. For a fixed number of filtered fields and terms, the computational complexity is $\mathcal{O}(N_{\rm G,FFT}\log N_{\rm G,FFT})$. However, when the number of terms is large, the multiplication and summation of the filtered density fields may become the dominant computational step.

\section{Efficient Computation of the Spherical Harmonics}\label{sec:efficient_SH_computation}
We may perform the numerical evaluation of spherical harmonics efficiently by expressing them in terms of Cartesian coordinates. Previous approaches have exploited this representation to compute higher-order correlation functions by summing over pairs of galaxies \cite{se_3pt_alg,friesen,encore,se_aniso_3pcf}. In particular, the spherical harmonics may be expressed as linear combinations of products of powers of Cartesian components,
\begin{equation}
Y_{\ell m}(\hatk)
=
\sum_{a+b+c\leq\ell}
A_{abc}^{\ell m}\;
\hat{k}_x^{a}\,\hat{k}_y^{b}\,\hat{k}_z^{c},
\end{equation}
where $\hat{k}_x$, $\hat{k}_y$, and $\hat{k}_z$ are the Cartesian components of the unit wave-vector. In our case, we evaluate the spherical harmonics directly in Fourier space, since the filtered density fields introduced in \Cref{sec:cubic-cubic,sec:Quadratic-Quadratic} depend on the $Y_{\ell m}(\hatk)$. 

We also propose to evaluate the spherical harmonics in a Fourier grid for each wave-vector. For a 3D grid with dimensions $L_x$, $L_y$, and $L_z$, the Fourier wave-vectors are given by
\begin{equation}
\veck=
2\pi\left(
\frac{n_x}{L_x},
\frac{n_y}{L_y},
\frac{n_z}{L_z}
\right),
\end{equation}
where $n_x$, $n_y$, and $n_z$ are the discrete Fourier-mode indices determined by the number of grid cells along each Cartesian direction. 

\paragraph{Pyramidal multiplication structure.} An efficient way of evaluating the spherical harmonics is to exploit their Cartesian representation and construct higher powers from previously computed ones. Following the approach illustrated in \cite{se_3pt_alg,friesen,encore}, we introduce the variables
\begin{equation}
K_{xy}\equiv\frac{k_x-ik_y}{k},
\qquad
K_z\equiv\frac{k_z}{k}.
\end{equation}
For $m\geq0$, the spherical harmonics may be written as
\begin{equation}
Y_{\ell-m}(\hatk)
=
\sqrt{
\frac{2\ell+1}{4\pi}\,
\frac{(\ell-m)!}{(\ell+m)!}
}\; K_{xy}^m\;
\frac{d^m\mathcal{L}_\ell(K_z)}{dK_{z}^m},
\label{eq:SH_Cartesian_Fourier}
\end{equation}
where $\mathcal{L}_\ell(u)$ is the Legendre polynomial. Since the derivatives of Legendre polynomials
\begin{align}\label{eq:derivative_Legendre}
\frac{d^m\mathcal{L}_\ell(K_z)}{dK_z^m}
&= \frac{2\ell-1}{\ell}
\left[
K_z\frac{d^m\mathcal{L}_{\ell-1}(K_z)}{dK_z^m}
+ m\frac{d^{m-1}\mathcal{L}_{\ell-1}(K_z)}{dK_z^{m-1}}
\right]- \frac{\ell-1}{\ell}
\frac{d^m\mathcal{L}_{\ell-2}(K_z)}{dK_z^m},
\end{align}
are also polynomials, the spherical harmonics may be constructed from powers of $K_{xy}$ and $K_z$. Rather than calculating each power independently, we may reuse previously computed powers through
\begin{equation}
K_{xy}^{m+1}=K_{xy}^m K_{xy},
\qquad
K_{z}^{m+1}=K_{z}^m K_{z}.
\label{eq:Pyramidal_Multiplication}
\end{equation}
For example, the first few spherical harmonics after $\ell=m=0$ are
\begin{align}
Y_{1-1}(\hatk)
&=
\sqrt{\frac{3}{8\pi}}\,K_{xy},\nonumber
\\
Y_{2-2}(\hatk)
&=
\sqrt{\frac{15}{32\pi}}\,K_{xy}^2,
\\
Y_{2-1}(\hatk)
&=
\sqrt{\frac{15}{8\pi}}\,K_{xy}K_z, \nonumber
\\
Y_{20}(\hatk)
&=
\sqrt{\frac{5}{16\pi}}\,(3K_z^2-1).\nonumber
\end{align}
Thus, the same powers of $K_{xy}$ and $K_z$ may be reused when evaluating different spherical harmonics. We refer to this successive construction as a \textit{pyramidal multiplication structure}, since higher-order terms are built from previously computed lower-order powers. Furthermore, it is sufficient to compute the harmonics with $m\leq0$, since those with positive $m$ may be obtained using
\begin{equation}
Y_{\ell m}(\hatk) = (-1)^m\,Y_{\ell-m}^{*}(\hatk).
\end{equation}

\paragraph{Vectorization and pre-computation.} An additional computational advantage arises from evaluating the spherical harmonics simultaneously across the entire Fourier grid. In particular, the quantities $K_{xy}$ and $K_z$ may be stored as 3D arrays, and their successive powers may be computed using vectorized array multiplications. Consequently, each multiplication is applied to all $N_{\rm G}$ Fourier-grid cells without explicitly looping over individual wave-vectors, requiring $O(N_{\rm G})$ operations for a fixed $(\ell,m)$. We note that we only need to compute all the required $Y_{\ell m}(\hatk)$ grids once, up to a chosen $\ell_{\max}$, and save them for future use without regard to the input data, model radial coefficients, or power spectrum. 

GPUs are particularly efficient at evaluating the spherical harmonics using the pyramidal multiplication structure, since the same Cartesian components and previously computed powers can be reused to evaluate many different harmonics at each grid point. This allows a large number of arithmetic operations to be performed on the same data, while the calculations can be parallelized across the Fourier grid.

However, the memory required to store these spherical-harmonic grids may become an important limitation, particularly when using GPUs. Since the spherical harmonics are generally complex-valued, a single grid containing $256^3$ cells requires approximately $0.27$ GB of memory when stored in double precision (complex128), while a $512^3$ grid requires approximately $2.15$ GB. However, we only need to store the harmonics with $m\leq 0$, since those with positive $m$ may be recovered using $Y_{\ell m}(\hatk)=(-1)^mY_{\ell,-m}^{*}(\hatk)$. Consequently, the number of independent spherical-harmonic grids up to $\ell_{\max}$ is $\sum_{\ell=0}^{\ell_{\max}}(\ell_{\max}+1)$. For example, for $\ell_{\max}=10$, we only need to store $66$ harmonic grids, requiring approximately $17.72$ GB and $141.90$ GB for resolutions of $256^3$ and $512^3$, respectively. These memory requirements are particularly relevant when compared to the available memory of modern GPUs, such as the NVIDIA H100, H200, and B200, with approximately $80$, $141$, and $180$ GB of memory, respectively. Consequently, storing all the spherical-harmonic grids simultaneously may not be feasible, especially at higher grid resolutions. An alternative approach is to store only the independent harmonics, exploiting the symmetry between positive and negative $m$, or to load the required harmonic grids as needed rather than keeping all of them in GPU memory. The numerical procedure is summarized in \Cref{alg:SH_Fourier}.

\begin{algorithm}[h!]
\begin{algorithmic}

\Require Fourier-grid dimensions $(L_x,L_y,L_z)$, grid resolution $(N_x,N_y,N_z)$, and $\ell_{\max}$

\State Construct the Fourier wave-vectors $\veck$

\State Compute $k=|\veck|$

\State Evaluate $K_{xy}=(k_x-ik_y)/k$ and $K_{z}=k_z/k$

\State Initialize $K_{xy}^0\gets1$ and $K_{z}^0\gets1$

\For{$m=1,\ldots,\ell_{\max}$}

    \State Compute $K_{xy}^m\gets K_{xy}^{m-1}k_{xy}$

    \State Compute $K_{z}^m\gets K_{z}^{m-1}K_{z}$

\EndFor

\For{$\ell=0,\ldots,\ell_{\max}$}

    \For{$m=0,\ldots,\ell$}

        \State Evaluate $d^m\mathcal{L}_\ell(K_{z})/dK_{z}^m$ using \Cref{eq:derivative_Legendre} and the powers of $K_{z}$

        \State Construct $Y_{\ell,-m}(\hatk)$ using \Cref{eq:SH_Cartesian_Fourier}
        
        \State Compute $Y_{\ell m}(\hatk)\gets (-1)^mY_{\ell-m}^{*}(\hatk)$
        
    \EndFor
    
    \State Save or reuse the resulting spherical-harmonic grid

\EndFor

\end{algorithmic}
\caption{Vectorized evaluation of the spherical harmonics
using the pyramidal multiplication structure.}
\label{alg:SH_Fourier}
\end{algorithm}
\newpage

\bibliographystyle{JHEP}
\bibliography{references}

\end{document}